\documentclass[preprint,review,times,12pt]{elsarticle}

\usepackage{amssymb}
\usepackage{amsmath}
\usepackage{subcaption}
\usepackage{float}
\usepackage[colorlinks=true,linkcolor=blue,citecolor=blue,urlcolor=blue]{hyperref}
\usepackage[T1]{fontenc}
\usepackage[utf8]{inputenc}
\usepackage[top=1in,bottom=1in,left=0.9in,right=0.9in]{geometry}
\usepackage{multirow}
\begin{document}
\captionsetup{font=normalsize}

\begin{frontmatter}

\title{Energetic basis of preferred interface orientations}

\author[1]{Jin-Yu Zhang\corref{cor1}}

\affiliation[1]{organization={Department of Mechanical Science and Bioengineering, The University of Osaka},
            city={Osaka},
            postcode={560-8531},
            country={Japan}}

\cortext[cor1]{~Corresponding author.\\
~~\textit{E-mail address}: zhangjinyuchengqi@gmail.com (J.-Y. Zhang)}

\begin{abstract}
The normal to a precipitate habit plane is often parallel to the difference \(\Delta\mathbf g=\mathbf g_A-\mathbf g_B\) between two reciprocal-lattice vectors, one from each crystal.  We show how this geometric condition follows from the translation symmetry of a rigid planar interface.  We join two periodic bulk density fields at a dividing plane and expand the interfacial free energy per unit area as a Fourier series in the two crystal translations.  Shifting both crystals together along the plane leaves the energy unchanged.  A pair of reciprocal vectors can therefore contribute only if their projections onto the plane coincide.  All nonzero differences from contributing pairs must then be parallel to the interface normal and to one another.  At a fixed orientation relationship, a single nonzero difference defines a candidate normal even when the crystals share no surface unit cell.  As the dividing plane moves through the fixed crystals, the energy contribution of that pair repeats over a distance \(1/|\Delta\mathbf g|\).  We then use classical density-functional theory to examine how strongly density waves in the two crystals couple across the plane.  A formal expansion in direct correlation functions of all orders gives the mixed part of each Fourier coefficient.  When low orders dominate and the coupling strengths are comparable, pairs of short reciprocal vectors can give rise to several strong harmonics.  Integration along the normal gives a sinc factor that describes cancellation over a finite interval.  The symmetry argument identifies candidate planes without assuming pairwise interactions.  Ranking them requires the amplitudes and phases of the contributing terms and the mean energy at each orientation.
\end{abstract}


\end{frontmatter}
\hypersetup{pdfauthor={Jin-Yu Zhang}}

\section{Introduction}
\label{sec:introduction}

Many precipitates adopt a reproducible orientation relationship (OR) with the surrounding matrix and develop broad facets with well-defined interface orientations (IOs).  In the crystallographic description of Zhang and Weatherly, a preferred habit plane or major facet is a singular interface \cite{ZhangWeatherly2005}.  One way to identify such a plane is to compare reciprocal-lattice vectors \(\mathbf g_A\) and \(\mathbf g_B\), one from each crystal.  For suitable pairs, the difference \(\Delta\mathbf g=\mathbf g_A-\mathbf g_B\) points along the interface normal \(\mathbf n\).  When several pairs identify the same plane, their nonzero differences are mutually parallel.

The two reciprocal vectors need not point along the interface normal themselves.  In fact, their difference can point in a direction that coincides with no reciprocal-lattice vector of either crystal.  The corresponding plane is then irrational in both crystals.  How does this geometric construction enter the interfacial energy when the crystals share no surface unit cell?

Several models relate interfacial energy to matching in reciprocal space.  Fletcher and co-workers calculated the interaction between specified crystal faces and found cusps in the energy near matching orientations \cite{Fletcher1964,FletcherAdamson1966,Fletcher1967,FletcherLodge1975}.  Other approaches weight near coincidences using interaction strengths or diffraction intensities \cite{WidjajaMarks2003,GautamHowe2011}.  Franke et al.\ and Theis and Franke examined how surface density waves match across epitaxial interfaces \cite{FrankeEtAl2007,TheisFranke2008}.  In the lattice-matching model of Runnels et al., the weight of a pair of bulk reciprocal vectors depends on how closely their projections onto the interface coincide \cite{Runnels2016,RunnelsThesis}.

Shifting both crystals together along an infinite plane preserves their relative positions and the way the plane cuts each crystal.  The interfacial energy must therefore stay the same.  We use this symmetry to show why the two reciprocal vectors in a contributing pair must have identical in-plane projections.  We then move the dividing plane through the fixed crystals and ask how far it must move for the contribution of one pair to repeat.

A separate question is why some pairs contribute much more strongly than others.  Section~\ref{sec:discussion} relates their contributions to the amplitudes of the density waves in each crystal and to correlations across the interface.  The Supplementary Material derives this relation using classical density-functional theory (cDFT).

\section{Rigid-interface model and translation symmetries}
\label{sec:functional-framework}

\subsection{Density-functional description of a rigid interface}
\label{ssec:minimal-functional}

Consider two crystals, \(A\) and \(B\), at coexistence.  We describe the system by the grand-potential functional \(\Omega[\rho]\) of cDFT at fixed temperature and chemical potentials \cite{Evans1979,Singh1991}.  In a multicomponent system, \(\rho\) stands for the densities \(\{\rho_\alpha\}\) of all species.  The two phases may have different compositions.  In the absence of an external field, a common translation of all species leaves the grand potential unchanged.  We express this invariance as
\begin{equation}
\Omega[\rho(\,\cdot-\mathbf a\,)]=\Omega[\rho]
\qquad
\text{for every }\mathbf a\in\mathbb R^3.
\label{eq:functional_translation_invariance}
\end{equation}
This symmetry holds for many-body interactions as well as for pair interactions.

Let the unit normal \(\mathbf n\) point from \(A\) to \(B\).  The signed distance \(z_\Gamma\) from the origin locates the dividing plane
\begin{equation}
\Gamma_{z_\Gamma}=\{\mathbf r:\mathbf n\cdot\mathbf r=z_\Gamma\}.
\label{eq:dividing_plane}
\end{equation}
To specify which crystal occupies each side, we introduce the two indicator functions
\begin{equation}
\chi_A(\mathbf r;z_\Gamma)=\Theta(z_\Gamma-\mathbf n\cdot\mathbf r),
\qquad
\chi_B(\mathbf r;z_\Gamma)=\Theta(\mathbf n\cdot\mathbf r-z_\Gamma),
\label{eq:indicators_simplified}
\end{equation}
where \(\Theta\) is the Heaviside step function.  On the \(A\) side, \(\chi_A=1\) and \(\chi_B=0\).  The values are reversed on the \(B\) side.

We position the periodic bulk densities \(\rho_A^{\mathrm b}\) and \(\rho_B^{\mathrm b}\) by translating them through \(\boldsymbol\tau_A\) and \(\boldsymbol\tau_B\), respectively.  Keeping only the part of each density on its own side of the plane gives
\begin{equation}
\rho_\Gamma(\mathbf r;\boldsymbol\tau_A,\boldsymbol\tau_B,z_\Gamma)=\chi_A(\mathbf r;z_\Gamma)\rho_A^{\mathrm b}(\mathbf r-\boldsymbol\tau_A)+\chi_B(\mathbf r;z_\Gamma)\rho_B^{\mathrm b}(\mathbf r-\boldsymbol\tau_B).
\label{eq:rigid_density_phase_origins}
\end{equation}
The interface is rigid in the sense that each crystal retains its bulk density right up to the plane.  The relative translation of the crystals is
\begin{equation}
\mathbf s=\boldsymbol\tau_B-\boldsymbol\tau_A.
\label{eq:relative_translation}
\end{equation}

Moving one crystal parallel to the interface changes how the two density patterns line up across the plane.  Moving it along the normal changes where the plane cuts its density pattern.  The latter change can occur even at fixed \(\mathbf s\) if both crystals move together relative to the plane.

We express all vectors in a common laboratory frame.  The relative orientation of the two reciprocal lattices \(\mathcal L_A^*\) and \(\mathcal L_B^*\) specifies the OR.  The lattices may be incommensurate, and the interface may be irrational with respect to either crystal.

To isolate the cost of joining the crystals, consider a region \(V_L\) of characteristic size \(L\) that contains an interface of area \(A_L\).  The two phases occupy volumes \(V_{A,L}\) and \(V_{B,L}\).  Contributions from the outer boundaries can scale with \(A_L\), so we take \(\Omega_{V_L}\) to be the grand potential with those contributions removed.  We subtract the grand potentials of the same volumes of bulk material and divide by the interfacial area.  The rigid interfacial free energy per unit area is then
\begin{equation}
\gamma_\Gamma(\mathbf n,z_\Gamma;\boldsymbol\tau_A,\boldsymbol\tau_B)
=
\lim_{L\to\infty}
\frac{
\Omega_{V_L}[\rho_\Gamma]
-\omega_A V_{A,L}
-\omega_B V_{B,L}
}{A_L},
\label{eq:rigid_excess_definition}
\end{equation}
where \(\omega_A\) and \(\omega_B\) are the bulk grand-potential densities.  They are equal at coexistence, so moving the dividing plane at fixed total volume does not change the bulk subtraction.  We assume that the limit in Eq.~\eqref{eq:rigid_excess_definition} exists and preserves translation symmetry.

\subsection{Two translation symmetries}
\label{ssec:periodicity-covariance}

Two different translations leave the interfacial energy unchanged.  First, shift crystal \(A\) by one of its own lattice vectors while keeping crystal \(B\) and the dividing plane fixed.  The density of \(A\) repeats exactly.  Thus, for every \(\mathbf R_A\in\mathcal L_A\),
\begin{equation}
\gamma_\Gamma(\mathbf n,z_\Gamma;\boldsymbol\tau_A+\mathbf R_A,\boldsymbol\tau_B)
=
\gamma_\Gamma(\mathbf n,z_\Gamma;\boldsymbol\tau_A,\boldsymbol\tau_B),
\label{eq:periodicity_A}
\end{equation}
and the analogous result holds for a shift of \(B\) by any \(\mathbf R_B\in\mathcal L_B\).  The energy is therefore periodic in each crystal translation separately.

Second, shift both crystals and the dividing plane together by an arbitrary vector \(\mathbf a\).  The shifted density field satisfies
\begin{equation}
\rho_\Gamma(\mathbf r;\boldsymbol\tau_A+\mathbf a,\boldsymbol\tau_B+\mathbf a,z_\Gamma+\mathbf n\cdot\mathbf a)=\rho_\Gamma(\mathbf r-\mathbf a;\boldsymbol\tau_A,\boldsymbol\tau_B,z_\Gamma).
\label{eq:density_translation_covariance}
\end{equation}
Equation~\eqref{eq:functional_translation_invariance} gives
\begin{equation}
\gamma_\Gamma(\mathbf n,z_\Gamma+\mathbf n\cdot\mathbf a;
\boldsymbol\tau_A+\mathbf a,
\boldsymbol\tau_B+\mathbf a)
=
\gamma_\Gamma(\mathbf n,z_\Gamma;
\boldsymbol\tau_A,
\boldsymbol\tau_B).
\label{eq:energy_translation_covariance}
\end{equation}
For an in-plane shift, \(\mathbf n\cdot\mathbf a=0\) and the dividing plane stays in place.  The energy must be unchanged for \emph{any} such shift, even one that is a lattice vector of neither crystal.  This is the symmetry that selects the reciprocal-vector pairs in Section~\ref{ssec:selection-rule}.

For a shift along the normal, Eq.~\eqref{eq:energy_translation_covariance} gives two equivalent ways to change where the plane cuts the crystals.  We can move the plane through the fixed crystals or move both crystals the same distance in the opposite direction through a fixed plane.

\section{Reciprocal-space selection and normal-position dependence}
\label{sec:selection}

\subsection{Double Fourier expansion}
\label{ssec:double-fourier}

Fix the normal \(\mathbf n\) and place the dividing plane at \(z_\Gamma=0\).  Since each crystal can be shifted independently by any of its lattice vectors, we can specify \(\boldsymbol\tau_A\) and \(\boldsymbol\tau_B\) within one unit cell of each crystal.  Expanding the energy in these two translations assigns one reciprocal vector to each crystal.  Thus each Fourier term carries a pair of indices, \((\mathbf g_A,\mathbf g_B)\).

We use the crystallographic convention \(\mathbf g\cdot\mathbf R\in\mathbb Z\) for reciprocal and direct lattice vectors of the same crystal.  We assume that the energy is square-integrable over the product of the two translation cells.  Its Fourier series then converges in the mean-square (\(L^2\)) sense.  With the sum taken over \(\mathcal L_A^*\) and \(\mathcal L_B^*\), we have
\begin{equation}
\gamma_\Gamma(\mathbf n,0;\boldsymbol\tau_A,\boldsymbol\tau_B)=\sum_{\mathbf g_A,\mathbf g_B}\mathcal R_{AB}(\mathbf g_A,\mathbf g_B;\mathbf n)\exp\!\left[2\pi\mathrm i(\mathbf g_B\cdot\boldsymbol\tau_B-\mathbf g_A\cdot\boldsymbol\tau_A)\right].
\label{eq:double_fourier_energy}
\end{equation}
We choose opposite signs in the exponential so that a common shift of the crystals brings out the difference \(\mathbf g_A-\mathbf g_B\).  Both signs of each reciprocal vector occur in the sum, so this convention only relabels the terms.  Because the energy is real,
\begin{equation}
\mathcal R_{AB}(-\mathbf g_A,-\mathbf g_B;\mathbf n)
=
\mathcal R_{AB}^*(\mathbf g_A,\mathbf g_B;\mathbf n).
\label{eq:coefficient_reality}
\end{equation}
The coefficient \(\mathcal R_{AB}(\mathbf0,\mathbf0;\mathbf n)\) is the energy averaged over both translations.  This average can vary with the interface orientation.  For a term with \(\mathbf g_A=\mathbf0\) and \(\mathbf g_B\neq\mathbf0\), only the position of \(B\) enters the phase.  Such a term can describe how the energy changes as the plane cuts through successive layers of \(B\).  Its coefficient can still depend on interactions with \(A\).  Interchanging the two crystals gives the converse case.  When both vectors are nonzero, the phase depends on both translations.

\subsection{Selection by a common in-plane translation}
\label{ssec:selection-rule}

Now shift both crystals by the same vector \(\mathbf a_\parallel\) in the interface plane.  The Fourier term for \((\mathbf g_A,\mathbf g_B)\) in Eq.~\eqref{eq:double_fourier_energy} acquires the factor
\begin{equation}
\exp\!\left[-2\pi\mathrm i
(\mathbf g_A-\mathbf g_B)_\parallel\cdot\mathbf a_\parallel\right].
\label{eq:common_translation_character}
\end{equation}
The subscript \(\parallel\) denotes projection onto the interface.  If the projections differ, we can choose a shift along their difference that changes the phase of this term.  Yet the energy must remain unchanged for every shift and every initial position of the two crystals.  Since the Fourier coefficients are unique in \(L^2\), the factor in Eq.~\eqref{eq:common_translation_character} must equal one for every shift whenever the coefficient is nonzero.  Hence
\begin{equation}
(\mathbf g_A-\mathbf g_B)_\parallel=\mathbf0.
\label{eq:selection_rule_simplified}
\end{equation}
The two reciprocal vectors must have the same projection onto the interface.  We call a pair that meets this condition \emph{symmetry-allowed}.  Its coefficient may still vanish.  For a nonzero difference, the matching in-plane components cancel, leaving only the normal component,
\begin{equation}
\Delta\mathbf g=\mathbf g_A-\mathbf g_B\parallel\mathbf n.
\label{eq:delta_g_rule_simplified}
\end{equation}

This result also lets us find a candidate plane directly from the two bulk lattices.  Fix the OR and choose one vector from each crystal.  If their difference is nonzero, the two possible signs of the plane normal are given by
\begin{equation}
\Delta\mathbf g_{ij}
=
\mathbf g_{A,i}-\mathbf g_{B,j},
\qquad
\mathbf n_{ij}=\pm
\frac{\Delta\mathbf g_{ij}}{|\Delta\mathbf g_{ij}|}.
\label{eq:candidate_normal_from_pair}
\end{equation}
The construction requires no surface unit cell.  Two nonzero vectors can give a plane irrational in both crystals.  If exactly one vector is zero, the other defines a rational plane in its own crystal.  If the two vectors coincide, their projections match on every plane and the pair selects no particular normal.

For several contributing pairs at the same interface, each nonzero difference must point along the same normal.  Thus
\begin{equation}
\Delta\mathbf g_1\parallel\Delta\mathbf g_2\parallel\cdots\parallel\mathbf n.
\label{eq:multiple_delta_g_parallel}
\end{equation}
This recovers the geometry of the \(\Delta\mathbf g\)-parallelism rules in precipitation crystallography \cite{ZhangWeatherly2005}.

\subsection{Dependence on the dividing-plane position}
\label{ssec:normal-position-simplified}

Next, hold both crystals fixed and move the dividing plane along \(\mathbf n\).  Changing \(z_\Gamma\) changes which parts of the two density patterns meet at the plane, even though their relative translation \(\mathbf s\) stays fixed.  To evaluate the energy at \(z_\Gamma\), we can return the plane to the origin by shifting the entire system through \(-z_\Gamma\mathbf n\).  Equation~\eqref{eq:energy_translation_covariance} then gives
\begin{equation}
\gamma_\Gamma(\mathbf n,z_\Gamma;\boldsymbol\tau_A,\boldsymbol\tau_B)
=
\gamma_\Gamma(\mathbf n,0;
\boldsymbol\tau_A-z_\Gamma\mathbf n,
\boldsymbol\tau_B-z_\Gamma\mathbf n).
\label{eq:normal_position_covariance}
\end{equation}
Inserting the shifted translations into Eq.~\eqref{eq:double_fourier_energy} gives
\begin{equation}
\begin{aligned}
\gamma_\Gamma(\mathbf n,z_\Gamma;\boldsymbol\tau_A,\boldsymbol\tau_B)
={}&\sum_{\mathbf g_A,\mathbf g_B}
\mathcal R_{AB}(\mathbf g_A,\mathbf g_B;\mathbf n)\\
&\times\exp\!\left\{2\pi\mathrm i
[\Delta g_{\mathbf n} z_\Gamma+\mathbf g_B\cdot\boldsymbol\tau_B
-\mathbf g_A\cdot\boldsymbol\tau_A]\right\}.
\end{aligned}
\label{eq:normal_position_fourier}
\end{equation}
Here \(\Delta g_{\mathbf n}=(\mathbf g_A-\mathbf g_B)\cdot\mathbf n\) is the difference between the normal components.  It gives the change in phase, in cycles, per unit displacement of the plane.

For each \(z_\Gamma\), Eq.~\eqref{eq:normal_position_fourier} holds in \(L^2\) over the two translation cells.  For a profile at fixed translations, we either truncate the Fourier sum or assume that the energy is continuous and the coefficients are absolutely summable.

Consider one pair other than \((\mathbf0,\mathbf0)\) with a nonzero coefficient.  Its phase at \(z_\Gamma=0\) is \(\psi_{AB}=2\pi(\mathbf g_B\cdot\boldsymbol\tau_B-\mathbf g_A\cdot\boldsymbol\tau_A)+\arg\mathcal R_{AB}\).  By Eq.~\eqref{eq:coefficient_reality}, the term with both vectors reversed is its complex conjugate.  Adding the two gives the real energy contribution
\begin{equation}
\gamma_{AB}^{(\mathbf g_A,\mathbf g_B)}(z_\Gamma)
=
2|\mathcal R_{AB}|
\cos\!\left[
2\pi\Delta g_{\mathbf n} z_\Gamma+\psi_{AB}
\right].
\label{eq:pair_cosine_simplified}
\end{equation}
If \(\Delta g_{\mathbf n}=0\), moving the plane leaves this contribution unchanged.  Otherwise the cosine completes one cycle when its phase changes by \(2\pi\).  The corresponding displacement is
\begin{equation}
H_{AB}=\frac{1}{|\Delta g_{\mathbf n}|}
=\frac{1}{|\Delta\mathbf g|}.
\label{eq:pair_period_simplified}
\end{equation}
The second equality follows because \(\Delta\mathbf g\) is parallel to the unit normal.  In the angular wave-vector convention \(\mathbf k=2\pi\mathbf g\), the same distance is \(H_{AB}=2\pi/|\Delta k_{\mathbf n}|\).

Equations~\eqref{eq:pair_cosine_simplified} and \eqref{eq:pair_period_simplified} separate three quantities.  The difference vector sets the spacing between successive minima of this cosine.  The phase \(\psi_{AB}\) fixes their positions within each period.  The oscillation amplitude is \(2|\mathcal R_{AB}|\).

\subsection{Families of symmetry-allowed reciprocal-vector pairs}
\label{ssec:families-simplified}

If two reciprocal vectors have the same in-plane projection, multiplying both by the same integer preserves the match.  We call a pair \((\mathbf g_{A0},\mathbf g_{B0})\) primitive if we cannot divide both vectors by the same integer \(k\geq2\) and keep each in its own reciprocal lattice.  For an allowed primitive pair with \(\Delta\mathbf g_0\neq\mathbf0\), let \(\Delta g_{0\mathbf n}=\Delta\mathbf g_0\cdot\mathbf n\).  The positive multiples form the harmonic family
\begin{equation}
(k\mathbf g_{A0},k\mathbf g_{B0}),
\qquad
k\Delta\mathbf g_0\parallel\mathbf n,
\qquad
k=1,2,\ldots.
\label{eq:harmonic_family_simple}
\end{equation}
Write \(\mathcal R_k=\mathcal R_{AB}(k\mathbf g_{A0},k\mathbf g_{B0};\mathbf n)\).  Adding the contributions of all members and their complex conjugates at fixed crystal positions gives
\begin{equation}
\gamma_{\mathcal F}(z_\Gamma)
=
2\operatorname{Re}\sum_{k=1}^{\infty}
\mathcal R_k
\exp\!\left\{
2\pi\mathrm i k
\left[\Delta g_{0\mathbf n}z_\Gamma+\mathbf g_{B0}\cdot\boldsymbol\tau_B-\mathbf g_{A0}\cdot\boldsymbol\tau_A\right]
\right\}.
\label{eq:family_fourier_series_simplified}
\end{equation}
When the first harmonic completes one cycle, the \(k\)th harmonic completes \(k\) cycles.  All members therefore repeat over the distance
\begin{equation}
H_{\mathcal F}=\frac{1}{|\Delta g_{0\mathbf n}|}
=\frac{1}{|\Delta\mathbf g_0|}.
\label{eq:family_period_simplified}
\end{equation}
The shortest repeat distance can be smaller.  For example, if only even harmonics contribute, the energy of the family also repeats after \(H_{\mathcal F}/2\).

For \(N\) families, the same frequency can occur more than once.  At fixed crystal positions we add the complex amplitudes at each signed frequency and omit any that cancel.  An exact repeat distance exists if and only if the remaining nonzero frequencies are integer multiples of a common frequency.  In particular, \(H_c>0\) is a common period if the first harmonic of every family completes an integer number of cycles over that distance.  For primitive frequencies \(\Delta g_{j0\mathbf n}\), this sufficient condition reads
\begin{equation}
\Delta g_{j0\mathbf n}H_c=m_j,
\qquad m_j\in\mathbb Z,
\qquad j=1,\ldots,N.
\label{eq:common_period_multiple_families}
\end{equation}
If the remaining frequencies are incommensurate, the energy profile is quasiperiodic and has no exact repeat distance.

Two pairs can have the same repeat distance and very different amplitudes.  To see which pairs can appreciably change the energy, we now examine the coefficients \(\mathcal R_{AB}\).

\section{Energetic ranking and connections to interface crystallography}
\label{sec:discussion}

\subsection{How density waves contribute to a Fourier coefficient}
\label{ssec:coefficient-anatomy}

A single Fourier coefficient of the interfacial energy can contain contributions from many different density waves.  To see why, consider the terms in the cDFT expansion that involve both crystals.  A mixed term of order \(p+q\) samples the density at \(p\) points in \(A\) and \(q\) points in \(B\), with \(p,q\geq1\).  At each point we expand the deviation of the bulk density from a homogeneous reference in Fourier components, or density waves.

For example, take two waves from \(A\) and one from \(B\).  When \(A\) moves, the phases of its two waves change together.  In their product, the change in phase depends on the sum \(\mathbf g_{A1}+\mathbf g_{A2}\).  Choosing two different waves with the same vector sum gives the same phase shift for their product, even if the amplitudes differ.

In general, let \(\mu=(\mathbf g_{A1},\ldots,\mathbf g_{Ap};\mathbf g_{B1},\ldots,\mathbf g_{Bq})\) specify a choice of waves.  The two sums \(\mathbf G_A=\sum_\alpha\mathbf g_{A\alpha}\) and \(\mathbf G_B=\sum_\beta\mathbf g_{B\beta}\) play the roles of \(\mathbf g_A\) and \(\mathbf g_B\) in Eq.~\eqref{eq:double_fourier_energy}.  The in-plane matching condition applies to these sums.  For an allowed pair \((\mathbf G_A,\mathbf G_B)\), the Supplementary Material shows that adding these contributions gives the mixed part of the Fourier coefficient
\begin{equation}
\begin{aligned}
\mathcal R_{AB}^{\mathrm{mix}}(\mathbf G_A,\mathbf G_B;\mathbf n)
&=\sum_{p,q\geq1}
\sum_{\mu\rightarrow(\mathbf G_A,\mathbf G_B)}
\mathcal R_\mu^{(p,q)},
\\
\mathcal R_\mu^{(p,q)}
&=\left[
\prod_{\alpha=1}^{p}\rho_A(\mathbf g_{A\alpha})
\prod_{\beta=1}^{q}\rho_B^*(\mathbf g_{B\beta})
\right]\mathcal N_\mu^{(p,q)}.
\end{aligned}
\label{eq:microscopic_contribution_factorization}
\end{equation}
The second line separates the amplitudes of the density waves from their coupling across the interface.  Here \(\rho_\lambda(\mathbf g)\) is the Fourier coefficient of the density deviation \(\Delta\rho_\lambda\) in phase \(\lambda\).  At \(\mathbf g=\mathbf0\), it equals the mean bulk density minus the reference density.  The complex conjugate for \(B\) follows from the sign convention in Eq.~\eqref{eq:double_fourier_energy}.

The factor \(\mathcal N_\mu^{(p,q)}\) describes how the direct correlation function couples these waves as the \(p+q\) points sample the two sides of the interface.  The first line of Eq.~\eqref{eq:microscopic_contribution_factorization} adds the resulting complex amplitudes, so different choices of waves can reinforce or cancel one another.  If one of the vector sums is zero, the full coefficient can also contain terms from the other crystal alone.

\subsection{Low-index planes and principal \texorpdfstring{\(\Delta\mathbf g\)}{Delta g} vectors}
\label{ssec:principal-pairs}

In a pair of superimposed diffraction patterns, the spots used to construct principal \(\Delta\mathbf g\) vectors usually correspond to low-index planes \cite{ZhangWeatherly2005}.  Equation~\eqref{eq:microscopic_contribution_factorization} suggests why these pairs can make appreciable contributions to the interfacial energy.

At finite temperature, the density peaks around atomic sites have a finite width.  Density waves with wavelengths much shorter than this width generally have small amplitudes.  Thus \(|\rho_\lambda(\mathbf g)|\) tends to decrease as \(|\mathbf g|\) increases, although the atomic basis can also extinguish individual components \cite{Singh1991}.  Diffraction spots often weaken in a similar way at large \(|\mathbf g|\), but their measured intensities also depend on scattering factors and multiple scattering.

Consider first \(p=q=1\).  The amplitude product in Eq.~\eqref{eq:microscopic_contribution_factorization} is then \(\rho_A(\mathbf G_A)\rho_B^*(\mathbf G_B)\).  If either wave is absent, this contribution vanishes.  Now compare the successive pairs \((k\mathbf G_{A0},k\mathbf G_{B0})\) in a harmonic family.  When both primitive vectors are short, several multiples can lie in the range where both crystals have strong density waves.  If one primitive vector is already long, its wave and its higher harmonics generally have small amplitudes.

At higher orders, several short vectors can add up to a long one.  If every vector from \(A\) has magnitude at most \(g_c\), their sum satisfies \(|\mathbf G_A|\leq p g_c\).  Reaching a large \(|\mathbf G_A|\) with short vectors alone therefore requires sufficiently many factors from \(A\).  The same reasoning applies to \(B\).

This argument favors families built from strong low-index waves when low orders dominate and the coupling factors are comparable.  The coupling itself varies with order, so the density amplitudes alone cannot establish the relative importance of different orders.

Even when several strong pairs select the same normal, their energy minima need not coincide.  At fixed crystal positions, two terms reinforce the preference for a given cut if both reach a minimum there.  If one term is near its maximum where the other is near its minimum, their effects oppose each other.  The phases in Eq.~\eqref{eq:pair_cosine_simplified} distinguish these cases.

\subsection{Cancellation along the interface normal}
\label{ssec:normal-filter}

Why must the in-plane projections match exactly while the normal components can differ?  Consider the \(p+q\) points in a mixed term and hold their relative positions fixed.  We can slide this set of points arbitrarily far along an infinite interface without changing which crystal each point samples.  If the two in-plane projections differ, the phase varies along the interface and the contributions cancel when averaged over an infinite area.

Along the normal, the displacement is limited.  As soon as one point crosses the plane, the set no longer samples the prescribed sides.  Let \(Z\) be the signed distance of the first point in \(A\) from the plane.  The allowed interval \(Z_-<Z<Z_+\) has length \(D_\perp=Z_+-Z_-\) and midpoint \(Z_c=(Z_-+Z_+)/2\).  For the normal mismatch \(\Delta G_{\mu\mathbf n}=(\mathbf G_A-\mathbf G_B)\cdot\mathbf n\), the coupling takes the form
\begin{equation}
\begin{aligned}
\mathcal N_\mu^{(p,q)}
&=-\frac{k_BT}{p!q!}\int_{D_\perp>0}\mathrm d\{\mathbf u\}\;
c^{(p+q)}(\{\mathbf u\})e^{2\pi\mathrm i\Phi_\mu(\{\mathbf u\})}
\mathcal W_\perp(\Delta G_{\mu\mathbf n};\{\mathbf u\},\mathbf n),
\\
\mathcal W_\perp(\Delta G_{\mu\mathbf n};\{\mathbf u\},\mathbf n)
&=\int_{Z_-}^{Z_+}e^{2\pi\mathrm i\Delta G_{\mu\mathbf n}Z}\,\mathrm dZ
=D_\perp e^{2\pi\mathrm i\Delta G_{\mu\mathbf n}Z_c}
\operatorname{sinc}(\pi\Delta G_{\mu\mathbf n}D_\perp).
\end{aligned}
\label{eq:normal_response_sinc}
\end{equation}
Here \(c^{(p+q)}\) is the direct correlation function.  The coordinates \(\{\mathbf u\}=\{\mathbf u_{A2},\ldots,\mathbf u_{Ap};\mathbf u_{B1},\ldots,\mathbf u_{Bq}\}\) locate the remaining points relative to the first one.  They contribute a phase of \(2\pi\Phi_\mu\), where \(\Phi_\mu=\sum_{\alpha=2}^{p}\mathbf g_{A\alpha}\cdot\mathbf u_{A\alpha}-\sum_{\beta=1}^{q}\mathbf g_{B\beta}\cdot\mathbf u_{B\beta}\).

The integral \(\mathcal W_\perp\) in the second line of Eq.~\eqref{eq:normal_response_sinc} shows how cancellation occurs.  At zero mismatch, all positions contribute in phase and \(\mathcal W_\perp=D_\perp\).  If \(|\Delta G_{\mu\mathbf n}|D_\perp=1\), the phase runs through one full cycle and the integral vanishes.  For other relative positions the interval can have a different length, so the same mismatch generally gives a different degree of cancellation.

For nonzero mismatch, \(|\mathcal W_\perp|\) cannot exceed either \(D_\perp\) or \(1/(\pi|\Delta G_{\mu\mathbf n}|)\), since \(\operatorname{sinc}(x)=\sin(x)/x\).  The envelope decays at large mismatch, although the magnitude oscillates within it.

\subsection{Energy periods, ledge heights, and interface migration}
\label{ssec:ledges}

Consider a single contributing pair with \(\Delta\mathbf g\neq\mathbf0\).  Its energy contribution repeats each time the dividing plane moves by \(H_{AB}=1/|\Delta\mathbf g|\) through the fixed crystals.  If only this term varies with \(z_\Gamma\), neighboring energy minima are \(H_{AB}\) apart.  When several terms contribute, their sum determines the positions of the minima.  Even a periodic profile can have several minima within one period.

Two minima correspond to two locally favorable cuts through the crystals.  Their separation suggests a possible ledge height.  Whether the terraces can meet in a single step depends on how their atomic planes join at the ledge.  This crystallographic constraint limits the possible combinations of step height and Burgers vector \cite{ZhangWeatherly2005,HirthPond1996,QiuZhang2008}.

The calculation above holds the relative translation \(\mathbf s\) fixed.  During shear-coupled migration, the crystals also move tangentially relative to one another, so \(\mathbf s_\parallel\) changes as the interface advances \cite{CahnTaylor2004,CahnMishinSuzuki2006}.  Experiments and simulations illustrate how ledge motion and shear coupling can connect different interface configurations \cite{HuangEtAl2021,ZhangEtAl2024,ZhangEtAl2026Preprint}.  To determine the migration barrier, one would need to follow the atomic rearrangements that carry the interface from one configuration to the next.

\section{Relation to earlier models and scope}
\label{sec:scope}

\subsection{Relation to earlier reciprocal-space energy models}
\label{ssec:prior-art-boundary}

The comparison with earlier models depends on which geometric quantities are specified at the outset.  Fletcher and co-workers started with two crystal faces.  They used surface reciprocal lattices to describe the mismatch along those faces and treated pair interactions across the interface together with elastic relaxation \cite{Fletcher1964,FletcherAdamson1966,Fletcher1967,FletcherLodge1975}.  In Eq.~\eqref{eq:candidate_normal_from_pair}, we can start with a pair of three-dimensional bulk reciprocal vectors and use their difference to find the plane itself.

For specified surfaces, Franke et al.\ and Theis and Franke related the energy to products of surface Fourier amplitudes weighted by the Fourier transform of the interaction \cite{FrankeEtAl2007,TheisFranke2008}.  Two noncollinear matching projections can constrain both components of the relative in-plane displacement.  To identify a candidate normal using Eq.~\eqref{eq:candidate_normal_from_pair}, a single pair with a nonzero difference suffices. 

The weighting schemes of Widjaja and Marks and of Gautam and Howe \cite{WidjajaMarks2003,GautamHowe2011} also draw attention to strong reciprocal components.  Equation~\eqref{eq:microscopic_contribution_factorization} shows how several products of density waves can contribute to a single Fourier coefficient of the energy.

The connection to the model of Runnels et al.\ is particularly direct \cite{Runnels2016,RunnelsThesis}.  In that model, the Fourier transform of a window on the interface weights each pair according to the difference between its in-plane projections.  In Eq.~\eqref{eq:common_translation_character}, this same difference determines how much the phase changes under an in-plane translation.  A related Fourier argument for common translations appears in the work of Canc\`es et al.\ on incommensurate layers \cite{Cances2017}.  In the present problem, translations within the plane constrain the two in-plane components of \(\Delta\mathbf g\).  The symmetry leaves the normal component unconstrained.  Its magnitude sets the spatial frequency of the corresponding energy term.

\subsection{Scope and limitations}

The selection rule in Eq.~\eqref{eq:selection_rule_simplified} applies to two periodic bulk densities joined at a rigid plane.  We require a well-defined energy per unit area in the large-area limit and square integrability over the two translation cells.  Under these conditions the rule follows from translation symmetry alone, without a common surface unit cell or a particular approximation for the interactions.

Estimating the coefficients requires additional assumptions.  The direct-correlation expansion must converge sufficiently well to interchange sums, integrals, and the large-area limit.  For sharply peaked crystal densities, convergence is not guaranteed \cite{Singh1991,Lutsko2010}.  Even if the series converges at every orientation, higher orders may matter more at some orientations than at others.  The sinc factor also depends on the sharp cut between the two crystals.  A diffuse interface would weight positions along the normal differently.  The bound in Section~\ref{ssec:normal-filter} applies before integration over the relative coordinates and summation over density waves.

The \(\Delta\mathbf g\)-parallelism rules and the associated Moir\'e-plane spacings are established results of precipitation crystallography \cite{ZhangWeatherly2005}.  Our derivation explains how this geometry enters the energy of a rigid interface.  To decide which plane has the lowest energy, one must compare the total excess for different orientations, including the mean \(\mathcal R_{AB}(\mathbf0,\mathbf0;\mathbf n)\) and the contributions at the relevant crystal translations.  Atomic relaxation, reconstruction, segregation, interfacial defects, and long-range elastic fields can change that ordering.  The rigid model leaves these effects and the mechanisms of migration unresolved.

\section{Conclusions}
\label{sec:conclusions}

A common translation along an infinite planar interface leaves its energy unchanged.  As a result, a pair of bulk reciprocal vectors can contribute to the Fourier expansion of the rigid interfacial energy only if
\((\mathbf g_A-\mathbf g_B)_\parallel=\mathbf0\).
At a fixed OR, each nonzero difference \(\Delta\mathbf g\) then gives a candidate interface normal, even for a plane irrational in both crystals.  All nonzero differences that contribute at the same plane are parallel to one another.

The mixed part of each coefficient collects all products of density waves that give the same two vector sums.  When low orders dominate and the coupling strengths are comparable, a family built from short reciprocal vectors can have several strong harmonics.  This helps explain the prominence of low-index pairs in the crystallographic construction.  The finite distance over which a set of points can straddle the interface gives a sinc factor that describes cancellation along the normal.

For fixed crystals, a contributing pair with nonzero \(\Delta\mathbf g\) gives an energy oscillation of period \(1/|\Delta\mathbf g|\) as the plane moves.  This period follows from geometry.  The relative depths and positions of the minima in the total energy depend on how the contributions add.  Comparing orientations also requires the mean energy at each orientation, which can vary even when all translation-dependent terms vanish.

\section*{Acknowledgements}

J.-Y.Z. acknowledges support from JSPS KAKENHI (Grant No. JP23K20037).

\clearpage
\setcounter{section}{0}
\setcounter{equation}{0}
\renewcommand{\theHsection}{supp.\arabic{section}}
\renewcommand{\theHsubsection}{supp.\arabic{section}.\arabic{subsection}}
\renewcommand{\theHequation}{supp.\arabic{equation}}
\renewcommand{\thesection}{S\arabic{section}}
\renewcommand{\thesubsection}{S\arabic{section}.\arabic{subsection}}
\renewcommand{\theequation}{S\arabic{equation}}

\pdfbookmark[0]{Supplementary Material}{supplement}
\begin{center}
\def\baselinestretch{1}
\Large Supplementary Material for\\
``Energetic basis of preferred interface orientations''\par\vskip18pt
\normalsize Jin-Yu Zhang\textsuperscript{a}\par\vskip10pt
\footnotesize\itshape
\textsuperscript{a}Department of Mechanical Science and Bioengineering, The University of Osaka, Osaka, 560-8531, Japan\par\vskip36pt
\hrule\vskip12pt
\hrule\vskip12pt
\end{center}

Here we use classical density-functional theory (cDFT) to derive the \emph{mixed} part of each Fourier coefficient in the main text.  Each mixed term contains at least one density deviation from each crystal.

We use single-component notation.  For mixtures, one sums over the species indices of the densities and direct correlation functions.  We assume sufficient convergence to interchange sums, integrals, and the large-area limit.  The symmetry argument in the main text holds independently of this assumption.

\section{Mixed \texorpdfstring{\(A\)--\(B\)}{A--B} terms in the direct-correlation expansion}
\label{sec:supp-expansion}

For a homogeneous reference of density \(\rho_{\mathrm{ref}}\), write \(\Delta\rho=\rho-\rho_{\mathrm{ref}}\) and \(\Delta\rho_\lambda=\rho_\lambda^{\mathrm b}-\rho_{\mathrm{ref}}\) for the full system and bulk phase \(\lambda\), respectively.  The formal Taylor expansion of the excess Helmholtz free energy about this reference is \cite{Evans1979,Singh1991}
\begin{equation}
\begin{aligned}
F_{\mathrm{exc}}[\rho]
={}&F_{\mathrm{exc}}[\rho_{\mathrm{ref}}]
+\mu_{\mathrm{exc}}^{\mathrm{ref}}
\int\Delta\rho(\mathbf r)\,\mathrm d^3\mathbf r
\\
&-k_BT\sum_{m=2}^{\infty}\frac{1}{m!}
\int c^{(m)}(\mathbf r_1,\ldots,\mathbf r_m)
\prod_{j=1}^{m}\Delta\rho(\mathbf r_j)
\prod_{j=1}^{m}\mathrm d^3\mathbf r_j .
\end{aligned}
\label{eq:supp-cdft-expansion}
\end{equation}
Here \(\mu_{\mathrm{exc}}^{\mathrm{ref}}\) is the excess chemical potential of the reference system.  The direct correlation function \(c^{(m)}\) couples the density deviations at \(m\) points.  Because the reference is homogeneous, translating all \(m\) points together leaves \(c^{(m)}\) unchanged.

The dividing plane \(\mathbf n\cdot\mathbf r=z_\Gamma\) has unit normal \(\mathbf n\) pointing from \(A\) to \(B\).  We identify the side occupied by each crystal using
\begin{equation}
\chi_A(\mathbf r)=\Theta(z_\Gamma-\mathbf n\cdot\mathbf r),
\qquad
\chi_B(\mathbf r)=\Theta(\mathbf n\cdot\mathbf r-z_\Gamma)
\label{eq:supp-indicators}
\end{equation}
where \(\Theta(x)=1\) for \(x>0\) and \(\Theta(x)=0\) for \(x<0\).  Joining the translated bulk densities at this plane gives
\begin{equation}
\Delta\rho(\mathbf r)
=\chi_A(\mathbf r)\Delta\rho_A(\mathbf r-\boldsymbol\tau_A)
+\chi_B(\mathbf r)\Delta\rho_B(\mathbf r-\boldsymbol\tau_B).
\label{eq:supp-rigid-density}
\end{equation}

Each point off the plane belongs to just one crystal.  The local ideal-gas and chemical-potential terms in the grand potential therefore separate into two half-space integrals.  The constant and linear terms in Eq.~\eqref{eq:supp-cdft-expansion} also give no mixed contribution.

At order \(m=p+q\), a mixed term samples \(p\) points in \(A\) and \(q\) in \(B\), with \(p,q\geq1\).  Permutation symmetry of \(c^{(m)}\) makes all \(m!/(p!q!)\) assignments equivalent.  Combining this count with the factor \(1/m!\) gives
\begin{equation}
\begin{aligned}
\Delta F_{AB}^{(p,q)}
=-\frac{k_BT}{p!q!}
\int &c^{(p+q)}
\left(\{\mathbf r_{A\alpha}\},\{\mathbf r_{B\beta}\}\right)
\\
&\times\prod_{\alpha=1}^{p}
\left[\chi_A(\mathbf r_{A\alpha})
\Delta\rho_A(\mathbf r_{A\alpha}-\boldsymbol\tau_A)\right]
\\
&\times\prod_{\beta=1}^{q}
\left[\chi_B(\mathbf r_{B\beta})
\Delta\rho_B(\mathbf r_{B\beta}-\boldsymbol\tau_B)\right]
\prod_{\alpha=1}^{p}\mathrm d^3\mathbf r_{A\alpha}
\prod_{\beta=1}^{q}\mathrm d^3\mathbf r_{B\beta}.
\end{aligned}
\label{eq:supp-mixed-term}
\end{equation}
Summing over \(p\) and \(q\) gives the mixed contribution
\begin{equation}
\Delta F_{AB}^{\mathrm{mix}}
=\sum_{p=1}^{\infty}\sum_{q=1}^{\infty}
\Delta F_{AB}^{(p,q)}.
\label{eq:supp-mixed-sum}
\end{equation}

\section{Reciprocal-vector decomposition in common and relative coordinates}
\label{sec:supp-reciprocal-decomposition}

To track the effect of translating either crystal, we write the bulk density deviations as Fourier series in the crystallographic convention,
\begin{equation}
\Delta\rho_\lambda(\mathbf r-\boldsymbol\tau_\lambda)
=\sum_{\mathbf g\in\mathcal L_\lambda^*}
\rho_\lambda(\mathbf g)
\exp\!\left[2\pi\mathrm i\mathbf g\cdot
(\mathbf r-\boldsymbol\tau_\lambda)\right],
\qquad \lambda=A,B.
\label{eq:supp-density-waves}
\end{equation}
Here \(\rho_\lambda(\mathbf g)\) is the Fourier coefficient of \(\Delta\rho_\lambda\).  Since the density is real, \(\rho_\lambda(-\mathbf g)=\rho_\lambda^*(\mathbf g)\).

Inserting Eq.~\eqref{eq:supp-density-waves} into Eq.~\eqref{eq:supp-mixed-term} gives products with one mode per point.  Following the main text, we label the modes in \(A\) by \(\mathbf g_{A\alpha}\) and those in \(B\) by \(-\mathbf g_{B\beta}\).  For one such choice \(\mu=(\mathbf g_{A1},\ldots,\mathbf g_{Ap};\mathbf g_{B1},\ldots,\mathbf g_{Bq})\), we define the two vector sums, their difference, and the amplitude product by
\begin{equation}
\begin{aligned}
\mathbf G_A&=\sum_{\alpha=1}^{p}\mathbf g_{A\alpha},
&
\mathbf G_B&=\sum_{\beta=1}^{q}\mathbf g_{B\beta},
&
\Delta\mathbf G_\mu&=\mathbf G_A-\mathbf G_B,
\\
\mathcal A_\mu&=
\prod_{\alpha=1}^{p}\rho_A(\mathbf g_{A\alpha})
\prod_{\beta=1}^{q}\rho_B^*(\mathbf g_{B\beta}).
\end{aligned}
\label{eq:supp-composite-vectors-amplitude}
\end{equation}
The product of the phase factors is
\begin{equation}
\begin{aligned}
&\prod_{\alpha=1}^{p}
\exp\!\left[2\pi\mathrm i\mathbf g_{A\alpha}\cdot
(\mathbf r_{A\alpha}-\boldsymbol\tau_A)\right]
\prod_{\beta=1}^{q}
\exp\!\left[-2\pi\mathrm i\mathbf g_{B\beta}\cdot
(\mathbf r_{B\beta}-\boldsymbol\tau_B)\right].
\end{aligned}
\label{eq:supp-selected-fourier-factors}
\end{equation}

To translate all \(p+q\) points together, we specify their positions relative to the first point in \(A\).  With \(\mathbf X=\mathbf r_{A1}\) and \(\mathbf u_{A1}=\mathbf0\), we write
\begin{equation}
\mathbf r_{A\alpha}=\mathbf X+\mathbf u_{A\alpha},
\qquad
\mathbf r_{B\beta}=\mathbf X+\mathbf u_{B\beta}.
\label{eq:supp-relative-coordinates}
\end{equation}
Let \(\{\mathbf u\}\equiv\{\mathbf u_{A2},\ldots,\mathbf u_{Ap};\mathbf u_{B1},\ldots,\mathbf u_{Bq}\}\) denote the independent relative coordinates and \(\mathrm d\{\mathbf u\}\) the product of their volume elements.  Their contribution to the phase, in cycles, is
\begin{equation}
\Phi_\mu(\{\mathbf u\})
=\sum_{\alpha=2}^{p}\mathbf g_{A\alpha}\cdot\mathbf u_{A\alpha}
-\sum_{\beta=1}^{q}\mathbf g_{B\beta}\cdot\mathbf u_{B\beta}.
\label{eq:supp-internal-phase}
\end{equation}
We now collect all terms proportional to \(\mathbf X\).  Using Eqs.~\eqref{eq:supp-relative-coordinates} and \eqref{eq:supp-internal-phase} in Eq.~\eqref{eq:supp-selected-fourier-factors} and including \(\mathcal A_\mu\) gives
\begin{equation}
\begin{aligned}
&\mathcal A_\mu\exp\!\left\{2\pi\mathrm i
\left[
\sum_{\alpha=1}^{p}\mathbf g_{A\alpha}\cdot
(\mathbf X+\mathbf u_{A\alpha}-\boldsymbol\tau_A)
-\sum_{\beta=1}^{q}\mathbf g_{B\beta}\cdot
(\mathbf X+\mathbf u_{B\beta}-\boldsymbol\tau_B)
\right]\right\}
\\
&\quad=\mathcal A_\mu
\exp\!\left\{2\pi\mathrm i
\left[\Delta\mathbf G_\mu\cdot\mathbf X
+\mathbf G_B\cdot\boldsymbol\tau_B
-\mathbf G_A\cdot\boldsymbol\tau_A
+\Phi_\mu(\{\mathbf u\})\right]\right\}.
\end{aligned}
\label{eq:supp-fourier-factor-separation}
\end{equation}
Only \(\Delta\mathbf G_\mu\cdot\mathbf X\) varies as the points move together at fixed crystal translations.  Write \(\mathbf X_\parallel\) for the in-plane projection of \(\mathbf X\) and \(Z=\mathbf n\cdot\mathbf X-z_\Gamma\) for its signed distance from the plane.  With \(\Delta G_{\mu\mathbf n}=\Delta\mathbf G_\mu\cdot\mathbf n\), we have
\begin{equation}
\Delta\mathbf G_\mu\cdot\mathbf X
=\Delta\mathbf G_{\mu\parallel}\cdot\mathbf X_\parallel
+\Delta G_{\mu\mathbf n}(Z+z_\Gamma).
\label{eq:supp-common-position-separation}
\end{equation}
Sliding the points parallel to the plane leaves \(c^{(p+q)}\) and the half-space factors unchanged.  We can therefore integrate \(\mathbf X_\parallel\) separately over a patch \(\mathcal P_\Gamma\) of area \(A_\Gamma\) to obtain
\begin{equation}
\begin{aligned}
\Delta F_{\mu,\Gamma}^{(p,q)}
={}&I_\Gamma(\Delta\mathbf G_{\mu\parallel})
\exp\!\left\{2\pi\mathrm i
[\Delta G_{\mu\mathbf n}z_\Gamma
+\mathbf G_B\cdot\boldsymbol\tau_B
-\mathbf G_A\cdot\boldsymbol\tau_A]\right\}
\mathcal R_\mu^{(p,q)},
\\
\mathcal R_\mu^{(p,q)}
={}&\mathcal A_\mu\mathcal N_\mu^{(p,q)},
\end{aligned}
\label{eq:supp-contribution-factorization}
\end{equation}
where the in-plane phase enters through
\begin{equation}
I_\Gamma(\Delta\mathbf G_{\mu\parallel})
=\int_{\mathcal P_\Gamma}
\exp(2\pi\mathrm i\Delta\mathbf G_{\mu\parallel}\cdot\mathbf X_\parallel)
\,\mathrm dA,
\label{eq:supp-lateral-factor}
\end{equation}
and the remaining integral is
\begin{equation}
\begin{aligned}
\mathcal N_\mu^{(p,q)}
=-\frac{k_BT}{p!q!}
\int &\mathrm dZ\,\mathrm d\{\mathbf u\}\;
c^{(p+q)}(\{\mathbf u\})
\exp[2\pi\mathrm i\Phi_\mu(\{\mathbf u\})]
\exp(2\pi\mathrm i\Delta G_{\mu\mathbf n}Z)
\\
&\times
\prod_{\alpha=1}^{p}
\Theta(-Z-\mathbf u_{A\alpha}\cdot\mathbf n)
\prod_{\beta=1}^{q}
\Theta(Z+\mathbf u_{B\beta}\cdot\mathbf n).
\end{aligned}
\label{eq:supp-normal-internal-response}
\end{equation}

If the in-plane projections match, the phase is constant across the patch.  Otherwise, contributions from different positions cancel in the large-area average.  For a uniform dilation of a fixed bounded measurable region of positive area, the Riemann--Lebesgue lemma gives
\begin{equation}
\lim_{A_\Gamma\rightarrow\infty}
\frac{I_\Gamma(\Delta\mathbf G_{\mu\parallel})}{A_\Gamma}
=
\begin{cases}
1,&\Delta\mathbf G_{\mu\parallel}=\mathbf0,\\
0,&\Delta\mathbf G_{\mu\parallel}\neq\mathbf0.
\end{cases}
\label{eq:supp-lateral-selection}
\end{equation}
Thus the matching condition applies to the sums \(\mathbf G_A\) and \(\mathbf G_B\) even when each contains several reciprocal vectors.

\section{Normal-coordinate integration and the grouped interface coefficient}
\label{sec:supp-normal-response}

Now move the same set of points along the normal.  Each \(A\) point must stay below the plane and each \(B\) point above it.  For fixed relative coordinates, the half-space factors in Eq.~\eqref{eq:supp-normal-internal-response} therefore restrict \(Z\) to the interval
\begin{equation}
Z_-(\{\mathbf u\};\mathbf n)<Z<Z_+(\{\mathbf u\};\mathbf n),
\label{eq:supp-normal-interval}
\end{equation}
where
\begin{equation}
\begin{aligned}
Z_-&=\max_\beta(-\mathbf u_{B\beta}\cdot\mathbf n),
&
Z_+&=\min_\alpha(-\mathbf u_{A\alpha}\cdot\mathbf n),
\\
D_\perp&=Z_+-Z_-,
&
Z_c&=\frac{Z_-+Z_+}{2}.
\end{aligned}
\label{eq:supp-window-geometry}
\end{equation}
If \(D_\perp\leq0\), no position places every point on its assigned side.  Otherwise, the allowed interval has length \(D_\perp\) and midpoint \(Z_c\).  Integrating the phase factor over this interval gives
\begin{equation}
\begin{aligned}
\mathcal W_\perp
(\Delta G_{\mu\mathbf n};\{\mathbf u\},\mathbf n)
&=\int_{Z_-}^{Z_+}
\exp(2\pi\mathrm i\Delta G_{\mu\mathbf n}Z)\,\mathrm dZ
\\
&=D_\perp
\exp(2\pi\mathrm i\Delta G_{\mu\mathbf n}Z_c)
\operatorname{sinc}
(\pi\Delta G_{\mu\mathbf n}D_\perp),
\end{aligned}
\label{eq:supp-normal-window}
\end{equation}
where \(\operatorname{sinc}(x)=\sin(x)/x\).  Integrating over the relative coordinates then gives
\begin{equation}
\begin{aligned}
\mathcal N_\mu^{(p,q)}
=-\frac{k_BT}{p!q!}
\int_{D_\perp>0}\mathrm d\{\mathbf u\}\;
c^{(p+q)}(\{\mathbf u\})
\exp[2\pi\mathrm i\Phi_\mu(\{\mathbf u\})]
\mathcal W_\perp.
\end{aligned}
\label{eq:supp-integrated-normal-response}
\end{equation}

For \(\Delta G_{\mu\mathbf n}\neq0\), the phase changes across the interval.  The bound
\(|\operatorname{sinc}(x)|\leq\min(1,1/|x|)\) gives
\begin{equation}
|\mathcal W_\perp|
\leq
\min\!\left(
D_\perp,
\frac{1}{\pi|\Delta G_{\mu\mathbf n}|}
\right).
\label{eq:supp-normal-window-bound}
\end{equation}
At \(\Delta G_{\mu\mathbf n}=0\), all positions contribute in phase and \(\mathcal W_\perp=D_\perp\).  For fixed relative coordinates, the interval remains finite as the interfacial area grows.  Thus cancellation at nonzero normal mismatch can be partial.

\newpage
Each reciprocal lattice is closed under addition, so \(\mathbf G_A\) and \(\mathbf G_B\) belong to their respective reciprocal lattices.  Several choices of density waves can yield the same pair.  They all depend on \(z_\Gamma\), \(\boldsymbol\tau_A\), and \(\boldsymbol\tau_B\) through the same phase factor in Eq.~\eqref{eq:supp-contribution-factorization}.  For \((\mathbf G_A-\mathbf G_B)_\parallel=\mathbf0\), adding their complex amplitudes gives the mixed part of the Fourier coefficient,
\begin{equation}
\mathcal R_{AB}^{\mathrm{mix}}(\mathbf G_A,\mathbf G_B;\mathbf n)
=\sum_{p,q\geq1}
\sum_{\mu\rightarrow(\mathbf G_A,\mathbf G_B)}
\mathcal R_\mu^{(p,q)}.
\label{eq:supp-grouped-coefficient}
\end{equation}
For unmatched pairs, the mixed coefficient vanishes by Eq.~\eqref{eq:supp-lateral-selection}.  Summing Eq.~\eqref{eq:supp-contribution-factorization} over all orders and mode choices gives \(\Delta F_{AB,\Gamma}^{\mathrm{mix}}\) for the patch.  With
\(\Delta G_{\mathbf n}=(\mathbf G_A-\mathbf G_B)\cdot\mathbf n\), the mixed contribution per unit area is
\begin{equation}
\begin{aligned}
\gamma_{AB}^{\mathrm{mix}}
={}&\lim_{A_\Gamma\to\infty}
\frac{\Delta F_{AB,\Gamma}^{\mathrm{mix}}}{A_\Gamma}
\\
={}&\sum_{p,q\geq1}
\sum_{\substack{\mu\\
\Delta\mathbf G_{\mu\parallel}=\mathbf0}}
\mathcal R_\mu^{(p,q)}
\exp\!\left\{2\pi\mathrm i
\left[\Delta G_{\mu\mathbf n}z_\Gamma
+\mathbf G_B\cdot\boldsymbol\tau_B
-\mathbf G_A\cdot\boldsymbol\tau_A\right]\right\}
\\
={}&\sum_{\substack{\mathbf G_A\in\mathcal L_A^*,\,
\mathbf G_B\in\mathcal L_B^*\\
(\mathbf G_A-\mathbf G_B)_\parallel=\mathbf0}}
\mathcal R_{AB}^{\mathrm{mix}}(\mathbf G_A,\mathbf G_B;\mathbf n)
\exp\!\left\{2\pi\mathrm i
\left[\Delta G_{\mathbf n}z_\Gamma
+\mathbf G_B\cdot\boldsymbol\tau_B
-\mathbf G_A\cdot\boldsymbol\tau_A\right]\right\}.
\end{aligned}
\label{eq:supp-total-mixed-energy}
\end{equation}
The sums include pairs with one or both vectors equal to zero.  For example, if \(p=2\) and the two vectors from \(A\) are opposite, then \(\mathbf G_A=\mathbf0\).  Their translation phases cancel, so the term is independent of \(\boldsymbol\tau_A\) even though it contains density amplitudes from \(A\).  The same argument applies to \(B\).  Reversing both vectors gives the complex conjugate contribution, so the sum is real.

For a given pair, all terms in Eq.~\eqref{eq:supp-grouped-coefficient} have the same normal mismatch \(\Delta G_{\mathbf n}\).  Their amplitudes \(\mathcal A_\mu\), internal phases \(2\pi\Phi_\mu\), and correlation functions \(c^{(p+q)}\) can differ.  The length and midpoint of the interval in \(\mathcal W_\perp\) also vary with the relative coordinates.  The bound in Eq.~\eqref{eq:supp-normal-window-bound} applies to each such interval.  It cannot rank the coefficients in Eq.~\eqref{eq:supp-total-mixed-energy} by normal mismatch alone.

\end{document}